\documentclass{raa}
\usepackage{cmap}
\usepackage[T1]{fontenc}
\usepackage{graphicx,times}
\usepackage{natbib}
\usepackage{amssymb,amsmath,booktabs,placeins}
\usepackage[hidelinks]{hyperref}
\bibpunct{(}{)}{;}{a}{}{,}

\begin{document}

\title{Rotation-selective instability in a pulsating protocluster model: bulk--surface mode separation and kinematic memory}

\setcounter{page}{1}

\author{Sardor Sharipbayevich Kutlimuratov
  \inst{1,*}\footnotetext{$*$Corresponding author: \textit{s.kutlimuratov@cspu.uz}}
\and Ikram Uralbayevich {Tadjibaev}
  \inst{1}}

\institute{Department of Physics, Chirchik State Pedagogical University,
104 Amir Temur Street, Chirchik 111700, Uzbekistan;
\textit{s.kutlimuratov@cspu.uz; ikram\_tadj@mail.ru}\\
\vs\no
{\small Author accepted manuscript in \textit{Research in Astronomy and Astrophysics}.\\
Accepted 26 December 2026. Published online 29 December 2026.\\
\href{https://doi.org/10.1088/1674-4527/aed3be}{DOI: 10.1088/1674-4527/aed3be}}}

\abstract{We compare volume and surface perturbations in an idealized rotating,
radially pulsating protocluster and place the linear thresholds beside an archival
nonlinear kinematic diagnostic. {We recompute seven critical curves from the
original Fortran equations at 51 rotations on the initial virial-ratio scale
$q_0=(2T/|U|)_0$. The highest detected edges shift by $0.1944$--$0.2624$ for
the three Camm surface modes and by $0.00142$--$0.00266$ for the three
higher-order Camm bulk modes. The Einstein bulk mode $(9,3)$ shifts by $0.1696$.
For the Camm pairs with $N=14$ and $N=16$, the surface edge overtakes the bulk
edge at $\Omega\simeq0.1280$ and $0.1103$, respectively.}
 Independently,
six digitized direct-$N$-body histories show rapid radialization followed by a
fluctuating, still radially biased state; late-time median anisotropy is
$0.50$--$0.92$. {A reported energy diagnostic error limits the particle
analysis to a description of the archived traces. The linear results support a
scale-selective hypothesis in which higher-order bulk modes favor colder initial
states and sectorial surface modes respond strongly to rotation.}
}

\authorrunning{S. S. Kutlimuratov \& I. U. Tadjibaev}
\titlerunning{Rotation-selective instability in a pulsating protocluster}

\maketitle

\section{Introduction}
\label{sect:intro}

The assembly of galaxy clusters is intrinsically multiscale. In the cosmological
setting, anisotropic collapse, accretion along filaments, and repeated mergers
connect the initial fluctuation field to the internal and peripheral substructure
of descendant haloes \citep{PressSchechter1974,WhiteRees1978,WhiteFrenk1991,Bond1996,Fakhouri2010}.
Modern reviews and simulations emphasize that observed protoclusters are extended,
evolving environments rather than isolated, spherical objects
\citep{KravtsovBorgani2012,Overzier2016,Chiang2013,Muldrew2015,AlbertsNoble2022,Vogelsberger2020,Schaye2023,DeLucia2024}.
The model studied here is therefore not a replacement for a cosmological
hydrodynamical calculation. Its narrower purpose is to isolate how spatial scale,
azimuthal structure, dynamical coldness, and rotation select instability channels
in a time-dependent self-gravitating background.

Even in idealized collisionless systems, ``relaxation'' is not a single observable.
A rapidly changing mean field can redistribute orbital energies and directions
without erasing all memory of the initial state \citep{Chandrasekhar1943,LyndenBell1967,AradLyndenBell2005,HjorthWilliams2010,RozierErrani2024}.
Radial orbital bias also changes the susceptibility of spherical systems to
nonspherical modes \citep{MerrittAguilar1985,AguilarMerritt1990,Nipoti2002,TrentiBertin2006}.
Consequently, a useful synthesis must distinguish a linear stability boundary from
a nonlinear kinematic diagnostic. Neither one, on its own, proves a particular
fragment morphology.

The nonstationary spherical-model programme developed by \citet{Nuritdinov1995}
and subsequent studies \citep{NuritdinovTadjibayev2014,Tadjibayev2015,Tadjibaev2017,GanievNuritdinov2022}
turns perturbation equations on a pulsating background into a periodic stability
problem. A recent calculation treated a different set of high-degree oscillation
modes \citep{Tadjibaev2026}. {Their bulk curves have $(N,n)=(9,7),(11,9)$
and $(18,16)$, each with $m=1$ or $m=n$, so their complete mode indices
differ from the configurations studied here.} The present work asks a complementary question:
when four bulk modes and three sectorial surface modes are placed on the same
$q_{\rm cr}(\Omega)$ scale, is their response to rotation comparable?

We make three contributions. {First, we recompute the critical curves
of seven configurations using the original mode equations and a common rotation
grid. We compare the new thresholds with surviving archival records.} Second,
we quantify rotation response
with both absolute and relative endpoint metrics, avoiding the misleading use of a
ratio alone when the zero-rotation threshold is small. {Third, we report six
archival direct-$N$-body anisotropy histories as a separate kinematic record.}

\section{Models and Evidence Provenance}
\label{sect:models}

\subsection{Pulsating, Rotating Background}

The idealized protocluster is a self-gravitating spherical system whose unperturbed
state executes radial pulsations and may rotate. Its initial dynamical temperature
is represented by
\begin{equation}
q_0=\left(\frac{2T}{|U|}\right)_0,
\label{eq:q0}
\end{equation}
where $T$ and $U$ are the initial kinetic and gravitational potential energies.
Small $q_0$ denotes a dynamically cold configuration. The dimensionless rotation
parameter $\Omega$ spans the interval $0\leq\Omega\leq1$ used in the archived
critical diagrams. {The archived source headers identify $(N,m)=(9,3)$ with
the pulsating Einstein variant and the other six configurations with the Camm
variant, denoted Kamm in the original files. Both are finite collisionless
spheres with spatially uniform density inside the pulsating boundary and
distinct orbital distributions \citep{Nuritdinov2025,Tadjibaev2017}.}

{The phase $\psi$ advances through $2\pi$ per pulsation. In Camm reference
units the radius is $R(\psi)=R_\ast(1+\lambda\cos\psi)/(1-\lambda^2)$.
The rotating distribution is $f_\Omega=f_{\rm even}(1+\Omega\widehat L_z)$,
with $\widehat L_z=r v_\perp\sin\theta\sin\eta$ in the nondimensional
variables of \citet[Equation~(1)]{Tadjibaev2017}. Here $v_\perp$ is the
transverse speed and $v_\perp\sin\eta=v_\varphi$. The odd contribution in
$v_\varphi$ vanishes in the density and the $v^2$ moment. The total $T$ in
Equation~\eqref{eq:q0} includes ordered motion. At fixed $\lambda$ the
rotation changes the partition of $T$ while preserving its total. Both
variants use the dimensionless coupling $m\Omega$ and $q_0=1-\lambda$.
In the Einstein variant $\Omega$ is defined through this coupling.}

The time-dependent background is deliberately idealized. It omits cosmological
expansion, continuous accretion, gas, cooling, star formation, and feedback.
These processes are essential in observed cluster populations
\citep{KravtsovBorgani2012,Vogelsberger2020,Schaye2023,Bulbul2024}, but retaining
them would prevent the present experiment from isolating a rotation--mode-family
interaction.

\subsection{Periodic Stability Problem}

Linearization about the pulsating background gives nonstationary dispersion
equations. {The spatial factor is $r^N Y_n^m(\theta,\varphi)$, with
$Y_n^m\propto P_n^m(\cos\theta)\exp({\rm i}m\varphi)$. The principal order
$N$ determines the radial factor $r^{N-n}$ relative to the solid harmonic,
$n$ is the spherical-harmonic degree and $m$ is the azimuthal wave number.
The selected bulk modes have $N>n$. The sectorial surface modes have
$N=n=m$.} In the notation of the source derivation, a representative component
has the form
\begin{equation}
(1+\lambda\cos\psi)\,\gamma_{\tau}''
+\lambda\sin\psi\,\gamma_{\tau}'
+\gamma_{\tau}=F_{N\tau}(\psi)\,a(\psi),
\label{eq:dispersion}
\end{equation}
where $\psi$ is the background phase, $\lambda=1-q_0$ describes pulsation amplitude
in the source parametrization and $\gamma_{\tau}$ is a perturbation component.
\begingroup
Primes are derivatives with respect to $\psi$. For $\tau=1,\ldots,N$ the
phase factor and coupled amplitude are
\[
\begin{aligned}
F_{N\tau}(\psi)&=(\lambda+\cos\psi)^{N-\tau}(\sin\psi)^{\tau-1},\\
a(\psi)&=s_N\sum_{j=1}^N(g_j+{\rm i}m\Omega h_j)\gamma_j .
\end{aligned}
\]
The real polynomials $g_j$ and $h_j$ give the nonrotating and
rotation-dependent contributions, respectively. With $B=1+\lambda\cos\psi$,
$s_N=B^{-(2N-2)}$ for the Camm modes and $s_9=3B^{-16}$ for the
Einstein mode.
\endgroup

The real and imaginary components and their phase derivatives form a first-order system
\begin{equation}
\frac{{\rm d}{\boldsymbol y}}{{\rm d}\psi}
=\mathbf{A}(\psi;q_0,\Omega,N,m){\boldsymbol y},
\qquad \mathbf{A}(\psi+P)=\mathbf{A}(\psi),
\label{eq:firstorder}
\end{equation}
with background period $P$. Integrating a fundamental matrix over one period gives
the monodromy matrix $\mathbf{M}$. The stability boundary is located where the
largest Floquet multiplier reaches unit modulus,
\begin{equation}
\rho[\mathbf{M}(q_{\rm cr},\Omega;N,m)]=1.
\label{eq:floquet}
\end{equation}
{The plotted $q_{\rm cr}(\Omega)$ is the highest detected edge as
$q_0$ is decreased. Disconnected instability intervals can occur below
that edge, as for $(9,3)$ at low rotation.}
Periodic-coefficient methods and their numerical conditioning are discussed by
\citet{YakubovichStarzhinskii1975}; the full coefficient hierarchy for this model
family is described in the cited nonstationary-model papers.

\subsection{Critical-diagram Archive and Selection Rule}

{S.~S. Kutlimuratov's unpublished DSc dissertation manuscript (2026)
reproduces the archived critical diagrams. We transcribed the historical
endpoints and checked their values against the plotted axes.}

{The recomputed set uses four bulk modes $(9,3)$, $(14,5)$, $(16,6)$
and $(18,6)$ and three sectorial surface modes $(11,11)$, $(14,14)$ and
$(16,16)$. The archived equations and corresponding threshold table
identify $m=5$ for the $N=14$ bulk mode used in the recomputation
(Appendix~\ref{sect:appendix}). The published diagrams for $(14,4)$
and $(15,5)$ \citep{KutlimuratovUJP2024} describe separate configurations.
The supplementary tables give the archived benchmarks and the recomputed
values. Table~\ref{tab:mode_indices} gives the full mode indices.}

A dispersion equation is also reported for the $(18,18)$ surface mode.
{We restrict the quantitative comparisons to modes with original
coefficient files and recomputed curves.} The machine-readable endpoint
table and the script that generates the comparison plots accompany
the manuscript.

\subsection{Direct-$N$-body Kinematic Archive}

{We examine archived direct-$N$-body calculations.
\citet{Kutlimuratov2024} report related finite-particle simulations.} Particle
positions were initialized from a Plummer density law \citep{Plummer1911}; in code
units $G=M=a=1$. The archived setup reports softened Newtonian gravity with
$\epsilon=0.05$, a second-order leapfrog step $\Delta t=0.05$, and evolution to
$t=100$. Six anisotropy panels are available for particle numbers
$N_{\rm p}=500,600,700,800,900,$ and $1000$. {The author supplied the
$N_{\rm p}=800$ panel separately because the archived composite figure
omitted it.}

We use the global anisotropy convention
\begin{equation}
A(t)=2-\frac{\sigma_{\theta}^{2}(t)+\sigma_{\phi}^{2}(t)}
{\sigma_{r}^{2}(t)}=2\beta(t),
\label{eq:anisotropy}
\end{equation}
where $\beta$ is the standard spherical velocity-anisotropy parameter. Thus
$A=0$ is isotropic, $A>0$ is radially biased, and $A<0$ is tangentially biased.
No clipping is applied to negative values.

Direct integration and force solvers can be tested to high standards
\citep{Aarseth2003,HeggieHut2003,BarnesHut1986,Springel2005,DehnenRead2011,NitadoriAarseth2012,Wang2015}.
{The archive lacks the particle code, initial velocities, verified initial
virial ratios, snapshots and per-component dispersions. A program error was
reported in the energy history. The records do not establish whether that error
affected the trajectories. We use the digitized $A(t)$ traces as descriptive
records and exclude the defective energy diagnostic from the analysis
\citep{Fischer2024}.}

\begin{table}
\begin{center}
\caption{Evidence Levels and Permitted Uses in This Work.}
\label{tab:evidence}
\small
\begin{tabular}{p{0.22\textwidth}p{0.31\textwidth}p{0.34\textwidth}}
\toprule
Record & Available evidence & Use in this work \\
\midrule
Seven mode thresholds & {Original mode equations, archived output and
recomputed $q_{\rm cr}(\Omega)$} &
{Rotation scans, numerical checks and matched-order comparisons} \\
$(18,18)$ surface mode & Dispersion equation, no verified critical diagram &
Excluded from numerical results \\
Six $A(t)$ histories & Raster curves with calibrated axes &
Descriptive digitization and robust window summaries \\
Energy histories & {Reported program error with unresolved trajectory effects} &
Excluded from figures, tables, and physical interpretation \\
\bottomrule
\end{tabular}
\end{center}
\end{table}

\section{Analysis}
\label{sect:analysis}

\subsection{Rotation-response Metrics}

For each mode we record the two {recomputed} endpoints $q_{\rm cr}(0)$ and
$q_{\rm cr}(1)$. Three complementary response measures are
\begin{align}
\Delta q_{\rm cr} &= q_{\rm cr}(1)-q_{\rm cr}(0), \\
R_{\Omega} &= \frac{q_{\rm cr}(1)}{q_{\rm cr}(0)}, \\
S_{\Omega} &= \ln R_{\Omega}.
\label{eq:metrics}
\end{align}
{$\Delta q_{\rm cr}$ measures the absolute shift of the upper instability
edge between the two rotation endpoints.} $R_{\Omega}$ and $S_{\Omega}$ measure multiplicative response but can be
large when $q_{\rm cr}(0)$ is small. A family difference is considered robustly
descriptive only when the absolute and relative measures agree.

The seven modes are physically selected cases, not random draws from a statistical
population. We therefore do not attach a frequentist significance test to the
bulk--surface contrast. We instead report complete pairwise separation, medians,
and the range of each family. This avoids treating the small, theory-selected mode
set as an iid sample.

\begingroup
We evaluate the archived dispersion coefficients in extended-precision
arithmetic. The DOP853 integrator
\citep{Hairer1993,Virtanen2020} evolves the fundamental matrix from
$\psi=0$ to $2\pi$ with relative tolerance $5\times10^{-10}$, absolute
tolerance $5\times10^{-12}$ and maximum phase step $0.18$. At each
$\Omega=0,0.02,\ldots,1$, a descending $q_0$ scan locates the highest
detected transition using $\ln\rho>10^{-4}$, then bisects the bracket to
a width below $10^{-6}$. The midpoint is the reported $q_{\rm cr}$.
For $(9,3)$ a denser scan also checks for lower edges at
$\Omega\leq0.12$.

At 72 matched points we compare spectral radii with surviving RADA
output for the four bulk modes. For the 37 archived values with
$\rho\geq1.01$, the largest relative difference is below $0.082\%$.
The surface calculations use the original coefficient files and the
earlier diagrams provide endpoint benchmarks.

We recompute 37 edges at five rotations with tolerances tightened by a
factor of 100 and the maximum step halved. The largest displacement is
$5.47\times10^{-7}$. Changing the detection level between
$2\times10^{-5}$ and $5\times10^{-4}$ leaves those refined brackets
unchanged at the reported resolution. RK45 confirms the classifications
on both sides of each tested edge. For $(18,6)$ the two archived
coefficient sets give edge differences below $1.84\times10^{-7}$ at
five test rotations. Appendix~\ref{sect:appendix} identifies the
inputs to this comparison. The supplementary tables contain the
brackets and sensitivity results.
\endgroup

\subsection{Digitization and Robust Summaries of $A(t)$}

{We extracted five anisotropy panels at native resolution from the
composite figure in Kutlimuratov's unpublished manuscript.} The blue
science trace and the horizontal $A=0$ and $A=2$ references were
identified in RGB space. Pixel coordinates were mapped linearly onto
$0\leq t\leq100$ and the calibrated $A$ axis. The one-pixel vertical scale is
$0.0025$--$0.0058$ in $A$ across the six panels. Gaps shorter than one output
column were linearly interpolated; no extrapolation beyond the plotted axes was
used. A seven-pixel running median is used only for visual presentation in
Figure~\ref{fig:anisotropy}; all values in Table~\ref{tab:anisotropy} come from the
unsmoothed digitized traces.

For each $N_{\rm p}$ we record the early maximum over $0\leq t\leq10$, the median
over $20\leq t\leq40$, and the median and median absolute deviation (MAD) over
$60\leq t\leq100$. These windows were fixed before comparing particle numbers.
The MAD describes temporal fluctuations in a single archived realization; it is
not a standard error and does not quantify seed-to-seed uncertainty.

\section{Results}
\label{sect:results}

\subsection{Coldness and Mode Order in the Bulk Family}

\begin{figure}[!htbp]
\centering
\includegraphics[width=0.98\textwidth]{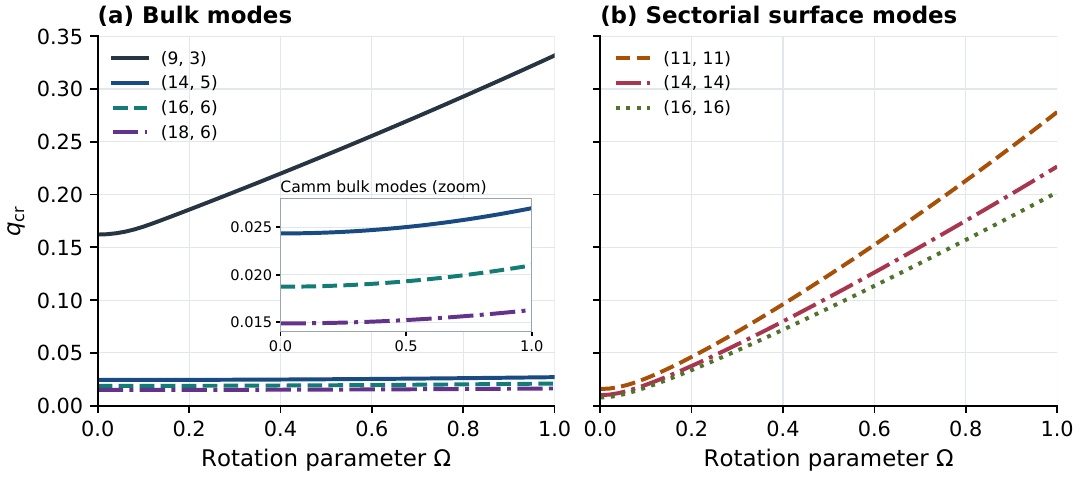}
\caption{{Recomputed upper instability edges at 51 rotations per mode.
The four bulk modes, including $(9,3)$, appear on the left and the three
sectorial surface modes on the right. Both panels use the same vertical
scale. The inset enlarges the three higher-order Camm bulk curves.}}
\label{fig:modes}
\end{figure}

\begingroup
Table~\ref{tab:modes} reports the endpoints and
Figure~\ref{fig:modes} shows the full rotation scans. At zero rotation,
the Einstein mode $(9,3)$ has an upper edge of $q_{\rm cr}=0.16210$.
The higher-order Camm bulk modes have upper edges of
$0.01488$--$0.02435$ and thus require colder initial states for
instability. Their endpoint shifts are $0.00142$--$0.00266$
($R_\Omega=1.10$--$1.12$), while the $(9,3)$ edge shifts by
$0.16961$ ($R_\Omega=2.05$).

At $\Omega=0$, $(9,3)$ has a cold branch with upper edge
$q_0\simeq0.152562$ and a second instability interval from
$q_0\simeq0.157648$ to $0.162101$. The gap between the branches narrows
as rotation increases (Figure~\ref{fig:band}). The archived thresholds
near $0.153$ and $0.162$ correspond to the two different upper edges.
\endgroup

\begin{table}[!htbp]
\begin{center}
\caption{{Recomputed Critical Virial-ratio Endpoints and Rotation-response Metrics.}}
\label{tab:modes}
\small
\begin{tabular}{llrrrrr}
\toprule
Family & $(N,m)$ & $q_{\rm cr}(0)$ & $q_{\rm cr}(1)$ & $\Delta q_{\rm cr}$ & $R_{\Omega}$ & $S_{\Omega}$ \\
\midrule
Bulk & $(9,3)$ & 0.162101 & 0.331712 & 0.169611 & 2.05 & 0.716 \\
Bulk & $(14,5)$ & 0.024350 & 0.027009 & 0.002660 & 1.11 & 0.104 \\
Bulk & $(16,6)$ & 0.018744 & 0.020996 & 0.002252 & 1.12 & 0.113 \\
Bulk & $(18,6)$ & 0.014877 & 0.016295 & 0.001419 & 1.10 & 0.091 \\
Surface & $(11,11)$ & 0.015784 & 0.278140 & 0.262356 & 17.62 & 2.869 \\
Surface & $(14,14)$ & 0.009982 & 0.226522 & 0.216540 & 22.69 & 3.122 \\
Surface & $(16,16)$ & 0.007732 & 0.202176 & 0.194444 & 26.15 & 3.264 \\
\bottomrule
\end{tabular}
\end{center}
\end{table}

\subsection{Rotation Selects Sectorial Surface Modes}

\begingroup
The sectorial surface thresholds range from $0.00773$ to $0.01578$
at $\Omega=0$ and from $0.20218$ to $0.27814$ at $\Omega=1$.
Their absolute edge shifts are $0.19444$--$0.26236$ and their
multiplicative responses are $17.62$--$26.15$. In all 12 pairwise
comparisons in our sample, the surface mode has the larger absolute
shift. The absolute and relative metrics give the same family ordering.

At fixed principal order, the $(14,14)$ surface edge overtakes the
$(14,5)$ bulk edge at $\Omega_\times\simeq0.12798$ and
$q_\times\simeq0.02439$. The $(16,16)$ surface edge overtakes the
$(16,6)$ bulk edge at $\Omega_\times\simeq0.11034$ and
$q_\times\simeq0.01877$ (Table~\ref{tab:crossings} and
Figure~\ref{fig:pairs}). We refine these crossings by bisecting in
$\Omega$ and recomputing both edges at each trial value. Each pair
shares $N$ and the Camm background. The indices $n$ and $m$ differ,
so the comparison probes the combined change in spatial structure
for these selected modes.
\endgroup

\subsection{Archival Kinematic Memory}

\begin{figure}[!htbp]
\centering
\includegraphics[width=0.98\textwidth]{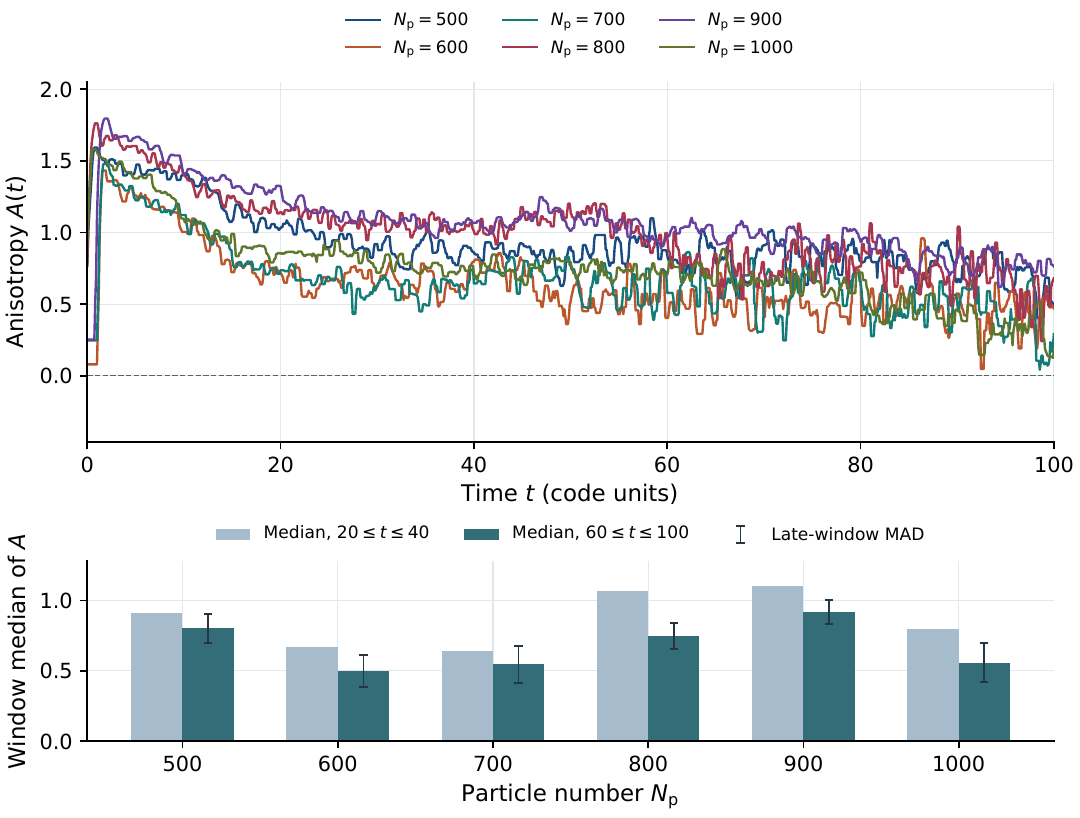}
\caption{{Axis-calibrated digitization of the six available direct-$N$-body
anisotropy histories (top) and robust window summaries (bottom). The running median
in the top panel is for display. Error bars in the bottom panel give the
late-window MAD of each digitized trace.}}
\label{fig:anisotropy}
\end{figure}

The digitized histories in Figure~\ref{fig:anisotropy} share a qualitative
sequence. $A(t)$ rises rapidly to an early maximum of $1.51$--$1.80$, indicating a
strong radial bias under the convention of Equation~\eqref{eq:anisotropy}. It then
declines non-monotonically and fluctuates. The $20\leq t\leq40$ medians span
$0.64$--$1.10$; the $60\leq t\leq100$ medians span $0.50$--$0.92$
(Table~\ref{tab:anisotropy}). All six late-window medians remain positive.

The decline in $A$ indicates partial isotropization {in the plotted
records}. Nor is there a monotonic particle-number sequence: the
$N_{\rm p}=900$ curve has the largest early peak and the largest late median,
whereas the $N_{\rm p}=600$ curve has the smallest late median. The
$N_{\rm p}=800$ history is intermediate, with an early peak of $1.776$ and a
late-window median of $0.750$. With one archived realization per plotted
$N_{\rm p}$, these differences cannot be separated from initial-seed variation or
finite-$N$ noise.

\FloatBarrier
\begin{table}[!htbp]
\begin{center}
\caption{Robust Summaries of the Digitized Anisotropy Histories.}
\label{tab:anisotropy}
\small
\begin{tabular}{rrrrrr}
\toprule
$N_{\rm p}$ & {Peak $A$} & {Time of peak} &
{Median $A_{20\text{--}40}$} & {Median $A_{60\text{--}100}$} &
{MAD$_{60\text{--}100}$} \\
\midrule
500  & 1.616 & 0.82 & 0.913 & 0.801 & 0.102 \\
600  & 1.509 & 1.73 & 0.670 & 0.497 & 0.114 \\
700  & 1.522 & 1.82 & 0.644 & 0.546 & 0.132 \\
800  & 1.776 & 0.91 & 1.068 & 0.750 & 0.092 \\
900  & 1.799 & 2.00 & 1.101 & 0.918 & 0.086 \\
1000 & 1.599 & 0.64 & 0.798 & 0.557 & 0.139 \\
\bottomrule
\end{tabular}
\end{center}
\end{table}

\FloatBarrier
\section{Discussion}
\label{sect:discussion}

\subsection{A Scale-selective Instability Hypothesis}

The endpoint hierarchy suggests two distinct control mechanisms. For high-order
bulk modes, the dominant filter is dynamical coldness: their zero-rotation
thresholds are small and rotation adds little to the accessible unstable domain.
For sectorial surface modes, rotation changes the force balance at the outer
boundary, where an $m=N$ deformation has maximal azimuthal structure. Their
upper edges {shift by roughly two tenths in $q_0$ across the scanned
rotation range. The reversals in the matched Camm pairs establish where
the surface edge overtakes the bulk edge for those specific configurations.}

The global $(9,3)$ mode bridges these regimes. Its threshold is already large at
zero rotation and approximately doubles. A plausible hierarchy is therefore:
lower-order bulk asymmetry can be available over a broad range of initial
conditions; high-order internal structure requires colder collapse; and rotation
opens additional high-order boundary channels. This is a statement about linear
accessibility. Relative growth rates, mode competition, and nonlinear saturation
were not recovered and could reverse the order in which visible structures
appear.

\subsection{What the $N$-body Curves Add---and What They Do Not}

The anisotropy histories add a nonlinear timescale context without validating a
specific perturbation mode. {Here kinematic memory refers to the positive
late-window medians in the six archived traces.} Such radial bias is dynamically
relevant because it can couple to nonspherical instabilities in collisionless
systems \citep{MerrittAguilar1985,AguilarMerritt1990,TrentiBertin2006}.
{The cold-collapse experiments of \citet{vanAlbada1982} and the
collective-instability analysis of \citet{FridmanPolyachenko1984} motivate
checks of both velocity anisotropy and time-dependent shape harmonics
before assigning a radial-orbit mechanism.}

The two archives cannot be matched mode by mode. The linear calculations use a
specified pulsating, rotating background and report stability boundaries. The
direct-$N$-body calculations use finite particle realizations and do not record
the harmonic power needed to identify $(N,m)$. A genuine validation would seed
one perturbation at a time, measure its early exponential growth, and compare the
measured neutral boundary with Equation~\eqref{eq:floquet}. Multi-mode runs would
then test nonlinear competition.

{For an unsoftened equilibrium Plummer sphere with equal masses, the
conventional half-mass relaxation time is
$t_{\rm rh}\simeq0.138N_{\rm p}(r_{\rm h}^3/GM)^{1/2}/\ln(0.4N_{\rm p})$
\citep{Spitzer1987}. With $r_{\rm h}\simeq1.305a$ and $G=M=a=1$ this
gives about 19--34 code time units for the sampled particle numbers.
This estimate gives the scale of finite-particle effects. A relaxation
time for the softened evolving realizations depends on their changing
density and velocity distributions.}

\subsection{Relation to Cosmological Protoclusters}

Observed protoclusters span large comoving volumes, contain multiple assembling
haloes, and are affected by selection and projection
\citep{Overzier2016,Chiang2013,Muldrew2015,AlbertsNoble2022}. Likewise, modern
cluster simulations follow hierarchical accretion and baryonic processes absent
from the present model \citep{Vogelsberger2020,Schaye2023,DeLucia2024}. It would
therefore be incorrect to identify a sectorial mode directly with a particular
observed clump count or to infer a cluster merger tree from Figure~\ref{fig:modes}.

The model instead proposes forward-modelling targets. At fixed dynamical state,
systems with larger spin proxies should show a stronger incidence of peripheral
azimuthal power than of comparable high-order interior power. At fixed rotation,
high-order internal power should increase toward dynamically colder states. These
predictions can be tested in controlled dissipationless simulations first, then in
cosmological zoom simulations by measuring harmonics in nested radial shells.
Projection, interlopers, and aperture selection must be included before comparison
with galaxy catalogues.

\subsection{Limitations and Required Validation}

Four limitations determine the strength of the conclusions.

First, the mode sample is sparse and theory-selected.
{A wider $(N,n,m)$ grid would test the generality of the separation.
Second, the edge shifts describe linear stability over a pulsation. The
amplification available during a finite collapse depends on the time
spent in the unstable region. Third, the reported precision checks
cover the tested edges and settings. Very narrow bands can lie between
coarse search points.} Fourth, the $N$-body archive contains one plotted
realization per particle number and no raw snapshots. Random-seed ensembles,
radial anisotropy profiles, shape diagnostics, and step/softening convergence
are necessary before any $N_{\rm p}$ trend is claimed.

{The available records do not isolate the effects of the reported energy
error on the particle trajectories. A corrected integration and independent
checks of force--potential consistency would be needed for an energetic or
virial timescale interpretation.}

\section{Conclusions}
\label{sect:conclusions}

{We recomputed the linear stability curves for seven perturbations
and examined six archived direct-$N$-body anisotropy histories.}
The main conclusions follow.

\begin{enumerate}
\item {The higher-order Camm bulk modes $(14,5)$, $(16,6)$ and $(18,6)$
have $q_{\rm cr}(0)=0.01488$--$0.02435$ and shifts of $0.00142$--$0.00266$
over $0\leq\Omega\leq1$.}
\item {The Einstein bulk mode $(9,3)$ shifts from $0.16210$ to $0.33171$.
The zero-rotation scan resolves a cold branch and a separate narrow band.}
\item {The sampled sectorial surface edges shift by $0.19444$--$0.26236$.
For $N=14$ and $N=16$, they overtake their matched bulk edges near
$\Omega=0.1280$ and $0.1103$, respectively.}
\item The six available anisotropy histories rapidly become radial and later
decline to fluctuating but still positive late-time medians of $0.50$--$0.92$.
{The medians describe kinematic memory in the plotted records.}
\item {The reported energy error has unresolved effects on the particle
trajectories. The linear calculations use separate dispersion-equation codes.}
\end{enumerate}

The defensible synthesis is a testable scale-selective hypothesis: coldness opens
high-order internal instability channels, whereas rotation preferentially opens
sectorial boundary channels. Establishing actual fragment production requires a
new, converged mode atlas and mode-seeded nonlinear simulations.

\begin{acknowledgements}
This research was carried out within the scientific programme associated with
project FZ-2020092851. The authors thank the developers and maintainers of the
software used in the original calculations. OpenAI ChatGPT (Codex) was used under
author supervision for English-language editing, document restructuring, and
assistance in drafting analysis and plotting code. The authors inspected the
source figures, verified all transcribed values and derived quantities, approved
the complete manuscript, and take responsibility for its content. The AI system
was not used as an author and did not create the underlying simulations or source
diagrams.
\end{acknowledgements}

\noindent\textbf{Author contributions.}
S.S.K.: conceptualization, investigation, data curation, formal analysis,
visualization, and writing---original draft. I.U.T.: conceptualization,
methodology, supervision, validation, and writing---review and editing. Both
authors approved the submitted version.

\noindent\textbf{Data and code availability.}
{Appendix~\ref{sect:appendix} identifies the archived inputs.
The supplement provides the original Fortran programs, surviving numerical
outputs, recomputed edges and their numerical checks, and the analysis and
plotting scripts. It also includes the digitized anisotropy traces, their
source panels and the window summaries.} Additional archived calculation
materials are available from the corresponding author on reasonable request.

\noindent\textbf{Conflict of interest.}
The authors declare no conflict of interest.

\clearpage
\appendix

\section{Reproducible Extraction Record}
\label{sect:appendix}

The supplied analysis script maps each source image to physical coordinates using
the visible axis limits, removes the two horizontal reference lines, identifies the
science trace in RGB space, and writes a row for every recovered output column.
{The supplement distinguishes the archival endpoints from the recomputed
curves. Its instructions reproduce the boundary grid, numerical checks,
matched-order crossings and rotation plots. The tables below give the
complete source indices and matched-order crossings. The additional figures
show both crossing windows, the low-rotation band of $(9,3)$ and all
seven individual rotation curves. Figures~\ref{fig:modes} and
\ref{fig:anisotropy} give the main rotation comparison and the original
kinematic diagnostic.}

\begin{table}[!htbp]
\centering
\caption{{Mode indices, background and original Fortran coefficient files.}}
\label{tab:mode_indices}
\small
\begin{tabular}{llcccl}
\toprule
Family & Background & $N$ & $n$ & $m$ & Source file\\
\midrule
Bulk & Einstein & 9 & 5 & 3 & \texttt{E9n5m3.FOR}\\
Bulk & Camm & 14 & 9 & 5 & \texttt{K14.FOR}\\
Bulk & Camm & 16 & 10 & 6 & \texttt{K16.FOR}\\
Bulk & Camm & 18 & 12 & 6 & \texttt{K18\_12\_6\_1.FOR}\\
Surface & Camm & 11 & 11 & 11 & \texttt{K11\_11\_10.FOR}\\
Surface & Camm & 14 & 14 & 14 & \texttt{K14\_14\_10.FOR}\\
Surface & Camm & 16 & 16 & 16 & \texttt{K16\_16.FOR}\\
\bottomrule
\end{tabular}
\end{table}

{The supplementary archive contains the programs in
Table~\ref{tab:mode_indices} under \texttt{sources/}. The assignment
\texttt{mm=5} in \texttt{K14.FOR} agrees with the threshold table
\texttt{KR14\_5.TXT} in \texttt{legacy/}. For $(18,6)$, the program
listed in Table~\ref{tab:mode_indices} yields the reported curve.
The source comparison uses \texttt{K18\_12\_6.FOR} as the second input.
The programs compute $m\Omega$ as \texttt{mu*mm}. Their
\texttt{FORCE} routines use \texttt{gr} and \texttt{gm} as the
variable prefixes for $g_j$ and $h_j$, respectively.
The C implementation evaluates these coefficients internally in
\texttt{long double} arithmetic. The supplement's file inventory
gives the paths to the numerical tables, digitized traces and scripts.}

\begin{table}[!htbp]
\centering
\caption{{Rotation and initial virial ratio at the intersections of the
Camm bulk and sectorial surface edges. The mode labels give the principal
order $N$ and azimuthal wave number $m$.}}
\label{tab:crossings}
\begin{tabular}{ccccc}
\toprule
$N$ & Bulk mode $(N,m)$ & Surface mode $(N,m)$ & $\Omega_\times$ & $q_\times$\\
\midrule
14 & $(14,5)$ & $(14,14)$ & 0.12798 & 0.02439\\
16 & $(16,6)$ & $(16,16)$ & 0.11034 & 0.01877\\
\bottomrule
\end{tabular}
\end{table}

\begin{figure}[!htbp]
\centering
\includegraphics[width=.99\textwidth]{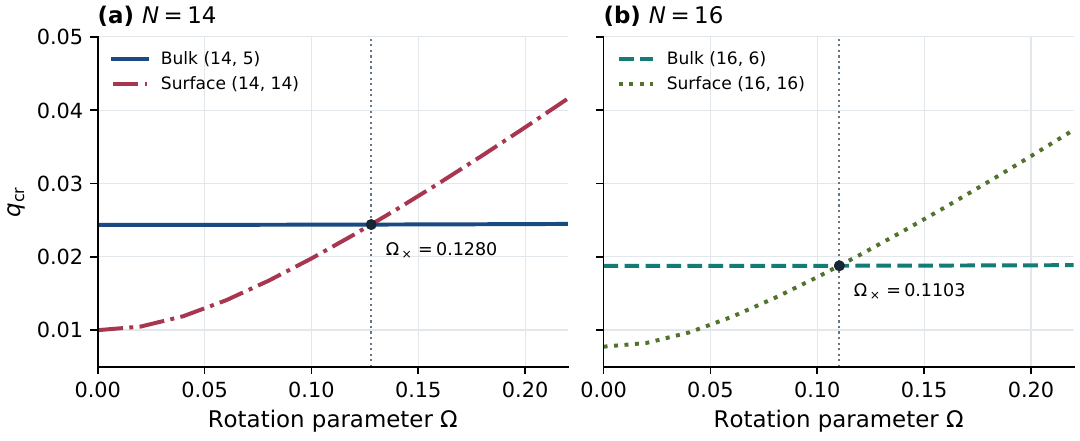}
\caption{{Camm critical curves near the crossings for $N=14$ and $16$.
The dots mark the refined crossings. The $N=14$ bulk curve uses
the source-confirmed $m=5$.}}
\label{fig:pairs}
\end{figure}

\begin{figure}[!htbp]
\centering
\includegraphics[width=.83\textwidth]{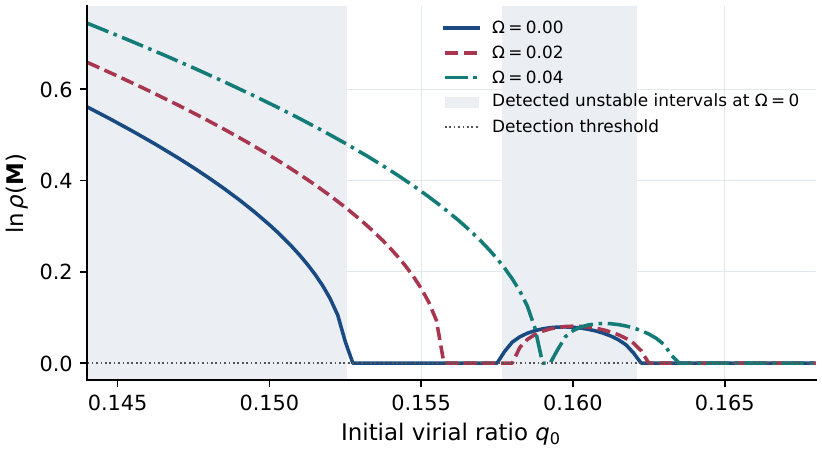}
\caption{{Growth per pulsation for the $(9,3)$ Einstein mode near the cold
edge and the narrow instability band. Shading shows the parts of the
displayed $q_0$ range that are unstable at $\Omega=0$ according to the
detection criterion. The dotted horizontal line shows the detection
level $\ln\rho=10^{-4}$.}}
\label{fig:band}
\end{figure}

\begin{figure}[!htbp]
\centering
\includegraphics[width=.99\textwidth]{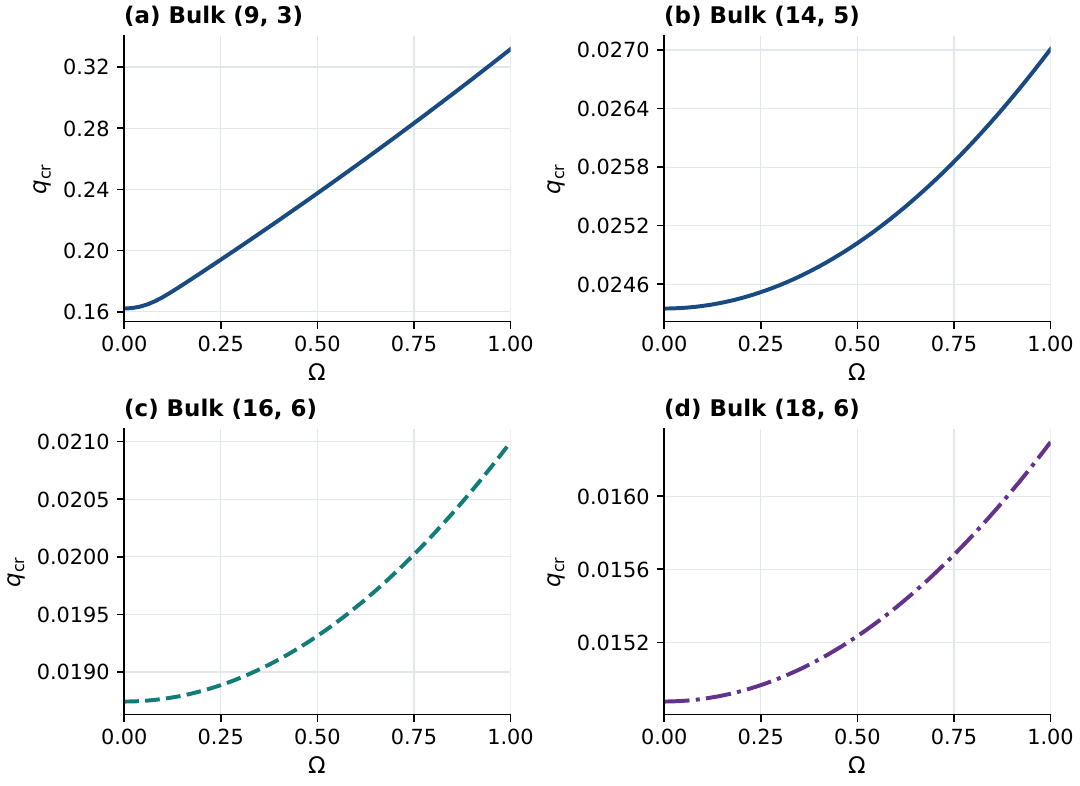}
\caption{{Individual critical curves for the four bulk modes.
The $(9,3)$ curve uses the Einstein background. The $(14,5)$, $(16,6)$
and $(18,6)$ curves use the Camm background. For $(9,3)$ the curve
follows the highest detected edge, as in Figure~\ref{fig:modes}.}}
\label{fig:bulk_individual}
\end{figure}

\begin{figure}[!htbp]
\centering
\includegraphics[width=.99\textwidth]{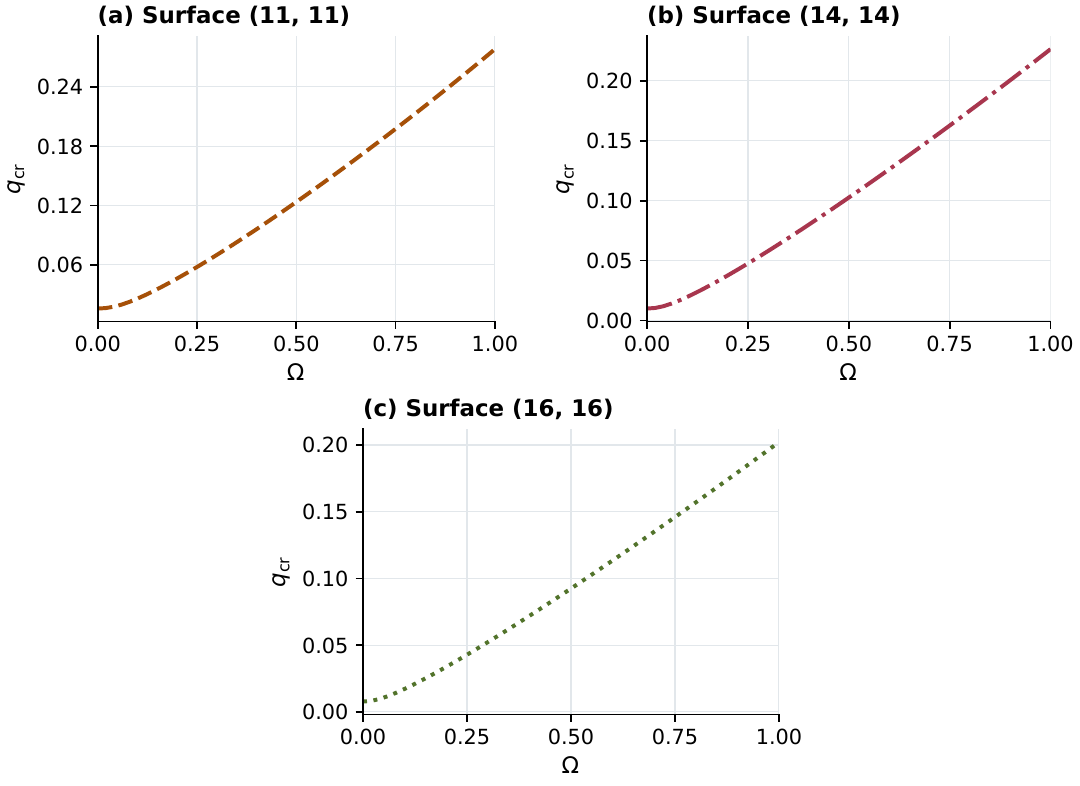}
\caption{{Individual critical curves for the three Camm sectorial
surface modes $(11,11)$, $(14,14)$ and $(16,16)$.}}
\label{fig:surface_individual}
\end{figure}

\FloatBarrier
\bibliographystyle{raa}
\bibliography{ms2026-0637}

\label{lastpage}
\end{document}